\documentclass[conference]{IEEEtran}
\IEEEoverridecommandlockouts

\usepackage{cite}
\usepackage{amsmath,amssymb,amsfonts}
\usepackage{algorithmic}
\usepackage{graphicx}
\usepackage{textcomp}
\usepackage{xcolor}
\def\BibTeX{{\rm B\kern-.05em{\sc i\kern-.025em b}\kern-.08em
    T\kern-.1667em\lower.7ex\hbox{E}\kern-.125emX}}
\begin{document}

\title{A Hybrid Vienna Rectifier With Switched Inductor-Capacitor Voltage Balancing Circuit for More Electric Aircraft
}

\author{\IEEEauthorblockN{Kranthi Panuganti}
\IEEEauthorblockA{\textit{School of Electrical Sciences} \\
\textit{Indian Institute of Technology Goa}\\
Goa, India \\
kranthi19242102@iitgoa.ac.in
}
\and
\IEEEauthorblockN{Sharvari Chanekar}
\IEEEauthorblockA{\textit{School of Electrical Sciences} \\
\textit{Indian Institute of Technology Goa}\\
Goa, India \\
sharvari25242102@iitgoa.ac.in }
\and
\and
\IEEEauthorblockN{Sheron Figarado}
\IEEEauthorblockA{\textit{School of Electrical Sciences} \\
\textit{Indian Institute of Technology Goa}\\
Goa, India \\
sheron@iitgoa.ac.in}
}

\maketitle

\begin{abstract}
More electric aircraft electrical power systems require compact and high-power-density power converters to interface variable-frequency ac generators with regulated high-voltage dc (270 V) buses. The Vienna rectifier is an attractive candidate for this application owing to its high efficiency, low device voltage stress, and absence of shoot-through; however, maintaining the voltage balance of its split dc-link capacitors can require additional sensing, control, or passive components. This paper proposes a hybrid Vienna rectifier incorporating a switched inductor-capacitor circuit (SLCC) for capacitor voltage balancing. The proposed SLCC enables energy transfer between the split dc-link capacitors while the inductor limits the transient balancing current, thereby allowing the use of a substantially smaller balancing capacitor. A design methodology for selecting the SLCC capacitance and inductance based on charge-transfer dynamics and balancing-current requirements is presented. The proposed converter is evaluated through MATLAB/Simulink simulations at a regulated dc-link voltage of 270 V under unequal loading conditions. The results demonstrate effective balancing of the split dc-link capacitor voltages, with a maximum voltage deviation of 3.9 V and a peak-to-peak balancing current of 26.5 A. Furthermore, compared with the capacitor-only balancing solution, the proposed SLCC reduces the weight of the passive components by 80.3\%. 
\end{abstract}


\section{Introduction}
Aircraft-related $CO_2$ emissions account for approximately 2\% of global emissions, with their environmental impact further amplified by high-altitude release \cite{ref1}. To mitigate the environmental impact of aviation and improve the overall efficiency of aircraft systems, the more electric aircraft (MEA) concept has emerged. The MEA approach progressively replaces conventional hydraulic and pneumatic subsystems with electrically driven alternatives, while propulsion systems remain predominantly non-electric, as demonstrated by modern aircraft such as the Boeing 787 \cite{ref2}. This transition has significantly increased the demand for efficient, compact, and reliable electrical power systems, making power electronic converters a key enabling technology in next-generation aircraft.

In aircraft electrical power systems, electrical energy generated by variable-speed ac generators, typically at 115 V and 360-800 Hz, must be converted into regulated dc power to supply low-voltage (28 V) and high-voltage (270 V or 540 V) dc buses. Consequently, ac-dc converters play a critical role in aircraft power conversion systems and are required to achieve high efficiency, low input current distortion, high power density, and low electromagnetic interference (EMI). In addition, bidirectional power-flow capability is increasingly desirable in modern aircraft to support functions such as engine starting. Based on galvanic isolation and power-flow capability, various rectifier topologies have been investigated for aircraft applications.
\begin{figure*}[t!]
		\centering
		\includegraphics[width=0.99\linewidth]{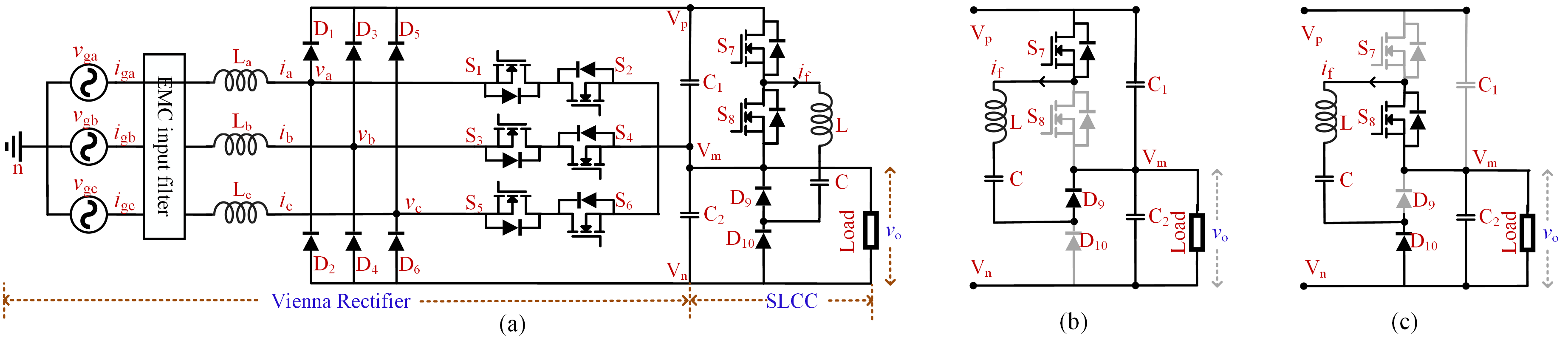}
		\caption{a) Circuit diagram of proposed hybrid Vienna rectifier and Operating modes of SLCC; b) Mode-I and c) Mode-II}
		\label{F1}
\end{figure*}
Conventional aircraft electrical architectures widely employ transformer rectifier units (TRUs), including multi-pulse autotransformer rectifier units (ATRUs), owing to their simplicity and reliability. However, these converters generally exhibit relatively high input current distortion and require bulky passive filtering components. Several multi-pulse ATRU configurations have therefore been investigated to improve input current quality and meet stringent aerospace standards\cite{ref3, ref4, ref5, ref6}. In \cite{ref3}, different 18-pulse ATRU configurations are investigated to identify an optimal structure for aircraft applications. In \cite{ref4}, a boost converter is incorporated at the output of an 18-pulse rectifier to improve dc-link regulation and eliminate the requirement for interphase transformers. Higher-pulse configurations, such as 24-pulse and 72-pulse ATRUs, have also been investigated to further reduce input current harmonics \cite{ref5, ref6}. Although these approaches provide improved power quality, the associated magnetic components and passive filters increase converter size and weight, which is undesirable for aircraft applications. Furthermore, PWM-controlled active front-end (AFE) rectifiers have been investigated for high-power and megawatt-scale aircraft electrical power systems. Active rectifiers based on two-level and multilevel topologies, such as neutral-point-clamped (NPC) and active neutral-point-clamped (ANPC) converters, provide tight dc bus voltage regulation, bidirectional power flow, and regenerative operation while reducing the requirement for bulky passive filtering. In \cite{ref6a}, multiple AFE rectifier modules are connected in series and parallel to achieve megawatt-level power conversion, and different AFE topologies are investigated in terms of input current harmonic distortion and efficiency, with the ANPC topology demonstrating improved performance. In \cite{ref6b}, an NPC-based rectifier is developed for a 4-MW aircraft electrical power system. Although active front-end rectifiers offer high performance and bidirectional operation, their increased number of active devices and associated control complexity can adversely affect converter power density and system complexity.

To achieve higher power density, dc-dc derived power-factor-correction (PFC) rectifiers have also been extensively investigated for MEA applications owing to their high power density, low total harmonic distortion (THD), and near-unity power factor operation \cite{ref7}-\cite{ref10}. In \cite{ref7}, a nonlinear compensator in the voltage loop is proposed to limit the large inrush current during the startup of a three-phase boost PFC converter while maintaining an acceptable startup time. Three-phase Ćuk and buck-boost PFC converters operating in discontinuous conduction mode (DCM) are presented in \cite{ref8} and \cite{ref9}, respectively. The DCM operation offers advantages such as inherent power-factor correction, reduced sensor requirements, simplified control, and increased power density. However, the design and control of these converters must account for the associated component stresses and operating limitations.

Among the various high-power-density rectifier topologies, Vienna rectifiers have attracted considerable attention for aircraft applications owing to their reduced switch count, simple control structure, and high power density \cite{ref10}, \cite{ref11}. In \cite{ref11}, a Vienna-based step-down converter is presented for 270 V aircraft dc bus applications. In this converter, a lift circuit is employed to balance the split dc-link capacitor voltages by alternately connecting the upper and lower capacitors. However, the direct parallel connection of the capacitors during the balancing process can result in large transient currents when a voltage mismatch exists between them. To limit these current surges, relatively large dc-link capacitances are required, which increases the converter size and weight and consequently reduces its power density.

To overcome this limitation, this paper proposes a modified switched-capacitor balancing circuit integrated with a Vienna rectifier by incorporating an additional inductor. The inductor limits the transient balancing current between the split dc-link capacitors, thereby enabling the use of smaller capacitance values. As a result, the proposed approach maintains capacitor voltage balance while reducing the overall converter size and weight, making it attractive for high-power-density aircraft electrical power systems.

\section{Description of Proposed Topology}
Fig. \ref{F1}(a) shows the proposed hybrid Vienna rectifier, which integrates a conventional three-phase Vienna rectifier with a switched inductor-capacitor circuit (SLCC). The variables $v_{gx}$ and $i_{gx}$ denote the grid-side voltage and current of phase $x$, respectively, while $v_x$ and $i_x$ represent the corresponding converter-side quantities, where $x\in{a,b,c}$. The split dc-link capacitors $C_1$ and $C_2$ form the dc-link of the Vienna rectifier, with $V_p$, $V_m$, and $V_n$ denoting the upper, midpoint, and lower dc-link potentials, respectively. The SLCC consists of two complementary switches $S_7$ and $S_8$, two diodes $D_9$ and $D_{10}$, an inductor ($L$), and a capacitor $C$. The SLCC provides an additional energy-transfer path between the split dc-link capacitors, thereby enabling capacitor voltage balancing while realizing the required step-down operation.

The operating principle of the SLCC is illustrated in Fig. \ref{F1}(b) and (c). Switches $S_7$ and $S_8$ are operated complementarily, and the corresponding diodes provide the required current paths during the switching transitions. In Mode I [Fig. \ref{F1}(b)], $S_7$ is turned ON and $S_8$ is turned OFF, establishing the charging path for capacitor $C$. During this interval, energy is transferred from the upper dc-link section to $C$ through the $L$. The inductor current gradually increases, and the stored energy in $C$ is subsequently utilized during the complementary operating mode. In Mode II [Fig. \ref{F1}(c)], $S_7$ is turned OFF and $S_8$ is turned ON, changing the connection of the SLCC and providing an energy-transfer path toward the lower dc-link section and the load. Consequently, the charge is alternately transferred between the SLCC capacitor and the split dc-link capacitors, which assist in maintaining their voltage balance. The presence of $L$ in SLCC, limits the rate of change of current during these charge-transfer processes and thereby suppresses the transient balancing current.

The role of the inductor $L$ can be understood by considering the SLCC without $L$. In this case, capacitor $C$ is directly connected to $C_1$ or $C_2$ during the respective operating modes. Any voltage difference between the capacitors results in rapid charge redistribution and, consequently, a large transient current. Since
\begin{equation}
i_f=\frac{dQ}{dt}=C\frac{dv_C}{dt},
\end{equation}
the transfer of charge within a short interval can produce significant current spikes, increasing the current stress and conduction losses of the semiconductor devices and capacitors. Increasing $C$ can reduce these transients; however, it requires a larger and heavier balancing capacitor, thereby reducing the converter power density. Therefore, the proposed SLCC incorporates $L$ in the charge-transfer path to limit the rate of current rise and suppress the transient current. This enables the use of a smaller balancing capacitor while maintaining effective voltage balancing.
\begin{figure}[t!]
		\centering
		\includegraphics[width=0.85\linewidth]{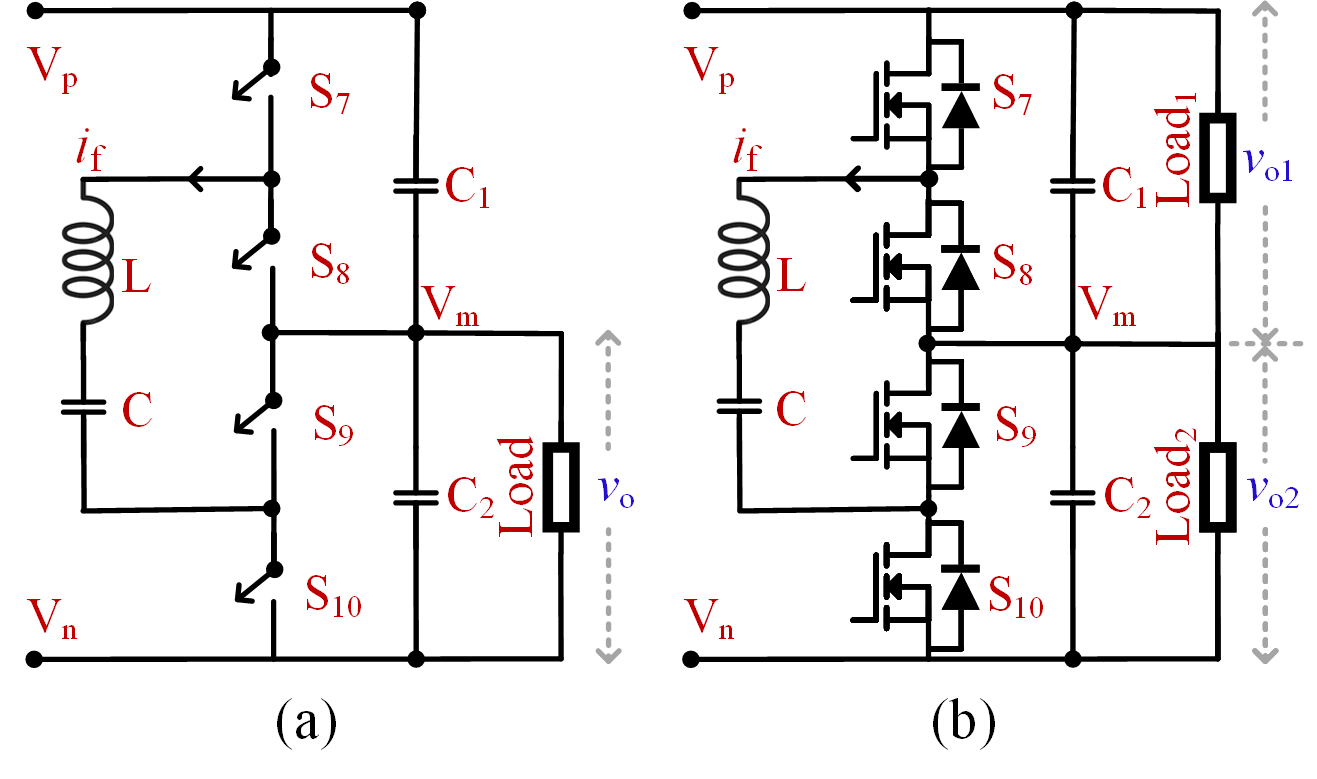}
		\caption{a) SLCC with ideal switches and b) SLCC with bidirectional switches for load on both split capacitors $C_1$ and $C_2$}
		\label{F5}
\end{figure}

\subsection{SLCC with respect to Load on Split Capacitors }
The SLCC employed in the proposed hybrid Vienna rectifier can be regarded as a specific implementation of the generalized SLCC topology shown in Fig. \ref{F5}(a). The generalized SLCC consists of four semiconductor switches, $S_7$-$S_{10}$, along with the inductor $L$ and capacitor $C$. Depending on the direction of energy transfer required between the split dc-link capacitors, these semiconductor devices can be configured as either controllable switches or diodes.

In the proposed hybrid Vienna rectifier shown in Fig. \ref{F1}, the load is connected only across the lower dc-link capacitor $C_2$. Therefore, $C_2$ continuously supplies power to the load and tends to discharge, while $C_1$ does not directly supply the load. To maintain the voltage balance between $C_1$ and $C_2$, the SLCC transfers energy from $C_1$ to $C_2$. Since the required energy transfer is unidirectional, only $S_7$ and $S_8$ need to be implemented as MOSFETs, whereas $S_9$ and $S_{10}$ can be replaced by diodes, as shown in Fig. \ref{F1}. The diodes provide the required current paths during the corresponding charge-transfer intervals, thereby reducing the number of active devices and simplifying the converter implementation. Similarly, if the load is connected only across $C_1$, the required energy transfer is from $C_2$ to $C_1$, and $S_7$ and $S_8$ can be implemented as diodes, while $S_9$ and $S_{10}$ are implemented as MOSFETs.

The above simplified configurations are applicable when the power imbalance between the split dc-link capacitors results in a predominantly unidirectional energy-transfer requirement. However, when independent loads are connected across both $C_1$ and $C_2$, the power drawn from the two capacitors can vary independently and requires bidirectional energy transfers. Such bidirectional energy transfer cannot be achieved with the diode-based implementation described above because the energy-transfer path is no longer actively controllable in both directions. Therefore, for applications involving independently varying loads across both split dc-link capacitors, all four devices, $S_7$-$S_{10}$, should be implemented as controllable MOSFETs, as shown in Fig. \ref{F5}(b). This generalized four-switch configuration enables bidirectional energy transfer between the split capacitors and provides greater flexibility for maintaining dc-link voltage balance under unequal loading conditions.

\begin{figure}[t!]
		\centering
		\includegraphics[width=0.975\linewidth]{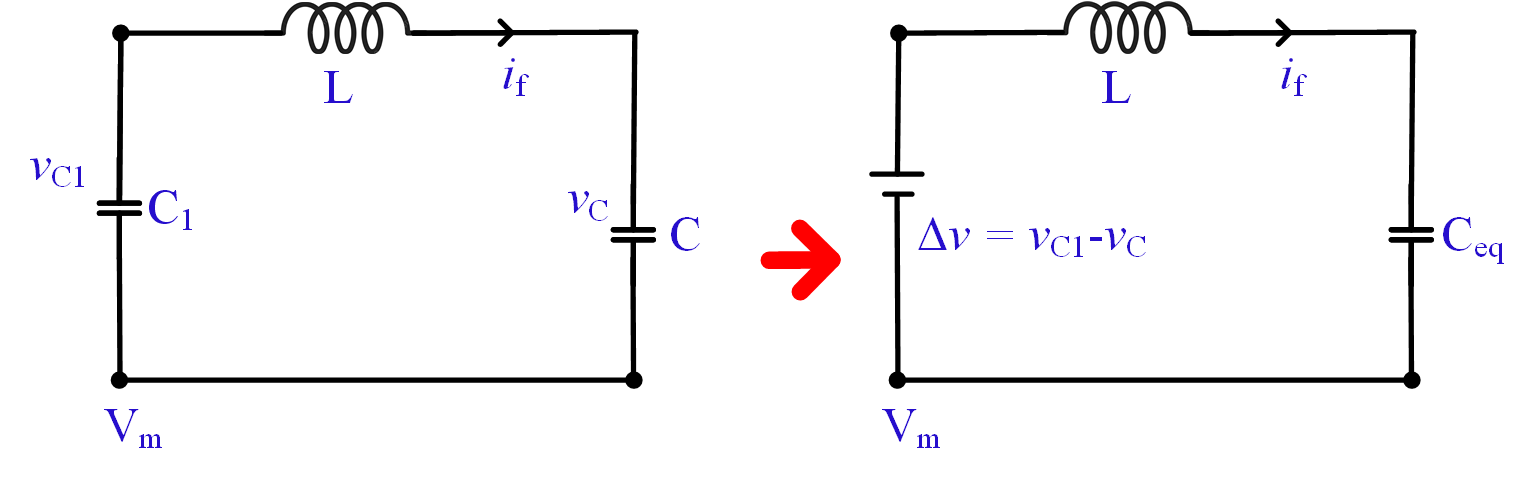}
		\caption{Equivalent circuit of SLCC during mode-I.}
		\label{F2}
\end{figure}
\subsection{Design of SLCC}
To derive the design equations for the SLCC, the Mode-I equivalent circuit shown in Fig. \ref{F2} is considered, corresponding to the operating condition in Fig. \ref{F1}(b). During this interval, the SLCC capacitor $C$ is connected to the upper dc-link capacitor $C_1$ through the inductor $L$, forming an LC charge-transfer path. The governing differential equations of this circuit are given by
\begin{equation}
L\frac{di_f}{dt}=v_{C_1}-v_C,
\end{equation}
\begin{equation}
C_1\frac{dv_{C_1}}{dt}=-i_f,
\end{equation}
\begin{equation}
C\frac{dv_C}{dt}=i_f.
\end{equation}
Defining the capacitor-voltage difference as $\Delta v=v_{C_1}-v_C$, the above equations can be combined to obtain
\begin{equation}
\frac{d^2\Delta v}{dt^2}
+
\frac{1}{L}
\left(
\frac{1}{C_1}+\frac{1}{C}
\right)
\Delta v=0.
\label{Eq_6}
\end{equation}
Considering the equivalent capacitance of the two capacitors as $C_{\mathrm{eq}}=\frac{C_1C}{C_1+C}$, (\ref{Eq_6}) can be expressed as a standard second-order LC system. Accordingly, the natural angular frequency of the charge-transfer circuit is given by
\begin{equation}
\omega_0=\frac{1}{\sqrt{LC_{\mathrm{eq}}}},
\end{equation}
and the corresponding natural frequency is
\begin{equation}
f_0=\frac{1}{2\pi\sqrt{LC_{\mathrm{eq}}}}.
\end{equation}
The design of the SLCC is therefore initiated by selecting an appropriate natural frequency $f_0$ to ensure sufficiently fast charge transfer between the capacitors. Subsequently, a relatively small value of $C$ is selected to minimize the size and weight of the balancing circuit while providing adequate charge-transfer capability. Once $f_0$ and $C$ are selected, the required inductance can be obtained from
\begin{equation}
L=\frac{1}{(2\pi f_0)^2C_{\mathrm{eq}}}.
\label{Eq_L}
\end{equation}
\begin{figure}[t!]
		\centering
		\includegraphics[width=0.875\linewidth]{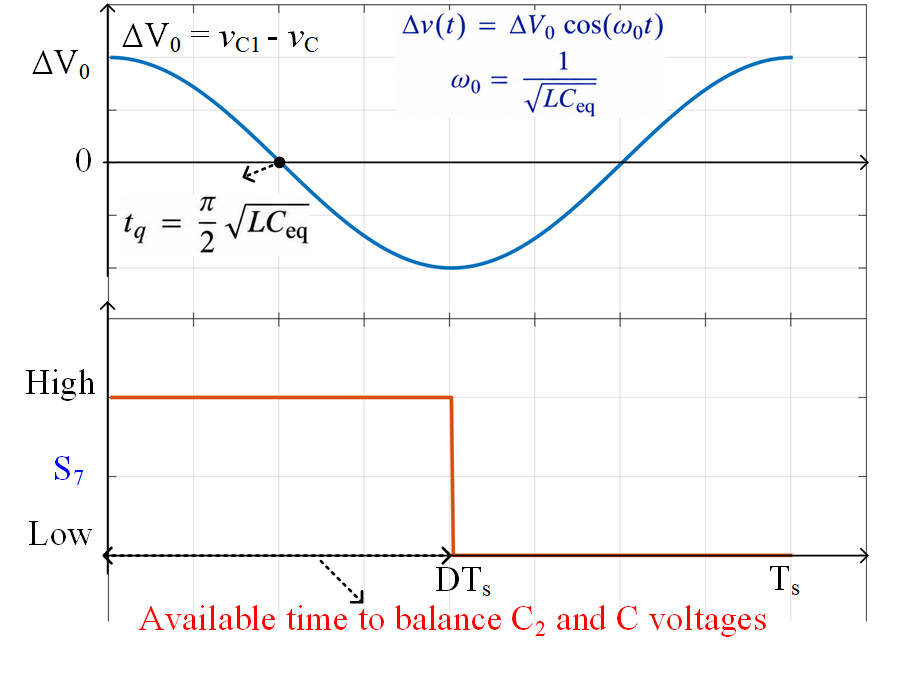}
		\caption{Illustration of capacitor's voltage dynamics.}
		\label{F4}
\end{figure}

Furthermore, since $C_1$ is considerably larger than the SLCC capacitor $C$, $C_{\mathrm{eq}}$ can be approximated as $C$, and (\ref{Eq_L}) can be used to determine the required value of $L$. The obtained value of $L$ is further verified based on the available charge-transfer interval. For a switching frequency $f_s$ and duty ratio $D$, the time available for charge transfer during a switching cycle ($t_{\mathrm{bal}}$) is shown in Fig. \ref{F4} and the same is given below as 
\begin{equation}
t_{\mathrm{bal}}=\frac{D}{f_s}.
\label{Eq_11}
\end{equation}
For a complete quarter-cycle charge transfer, the required time is
\begin{equation}
t_q=\frac{\pi}{2}\sqrt{LC_{\mathrm{eq}}}.
\label{Eq_12}
\end{equation}
Therefore, the available switching interval should be greater than the required charge-transfer time, i.e.,
\begin{equation}
t_q \leq t_{\mathrm{bal}}.
\label{Eq_13}
\end{equation}
Substituting (\ref{Eq_11}) and (\ref{Eq_12}) into (\ref{Eq_13}) gives
\begin{equation}
L\leq
\frac{4D^2}
{\pi^2f_s^2C_{\mathrm{eq}}}.
\label{eq:L_max}
\end{equation}
Thus, the value of $L$ obtained from the selected natural frequency is verified to ensure that sufficient time is available for the required charge transfer at the selected switching frequency.

In addition to the charge-transfer time, the inductance must be selected to limit the transient balancing current. Considering a maximum voltage difference of $\Delta v_{\max}$ between $C_1$ and $C$, the maximum balancing current can be estimated by equating the energy initially stored in the equivalent capacitance to the maximum energy stored in the inductor:
\begin{equation}
\frac{1}{2}C_{\mathrm{eq}}\Delta v_{\max}^{2} = \frac{1}{2}LI_{f,\mathrm{pk}}^{2}.
\end{equation}
Accordingly, the peak balancing current is given by
\begin{equation}
I_{f,\mathrm{pk}}=\Delta v_{\max}
\sqrt{\frac{C_{\mathrm{eq}}}{L}}.
\label{Eq_Ifpk}
\end{equation}
For the proposed SLCC, the maximum voltage deviation is considered as $5\%$ of the nominal upper dc-link capacitor voltage ($\Delta v_{\max}=0.05v_{C_1}$). Using (\ref{Eq_Ifpk}), the resulting peak balancing current can then be evaluated for the selected values of $L$ and $C$. This ensures that the inductor limits the transient current to an acceptable level while maintaining the required charge-transfer speed.

Based on the above design considerations, For the selected natural frequency of $f_0=50$ kHz and  a low-value balancing capacitor of $C=4.7~\mu\mathrm{F}$, the corresponding inductance obtained from (\ref{Eq_L}) is approximately $2.2~\mu\mathrm{H}$. Therefore, the selected values of $L=2.2~\mu\mathrm{H}$ and $C=4.7~\mu\mathrm{F}$ provide a suitable trade-off between charge-transfer speed, transient current limitation, and power density.

\begin{figure*}[t!] 
		\centering
		\includegraphics[width=0.99\linewidth]{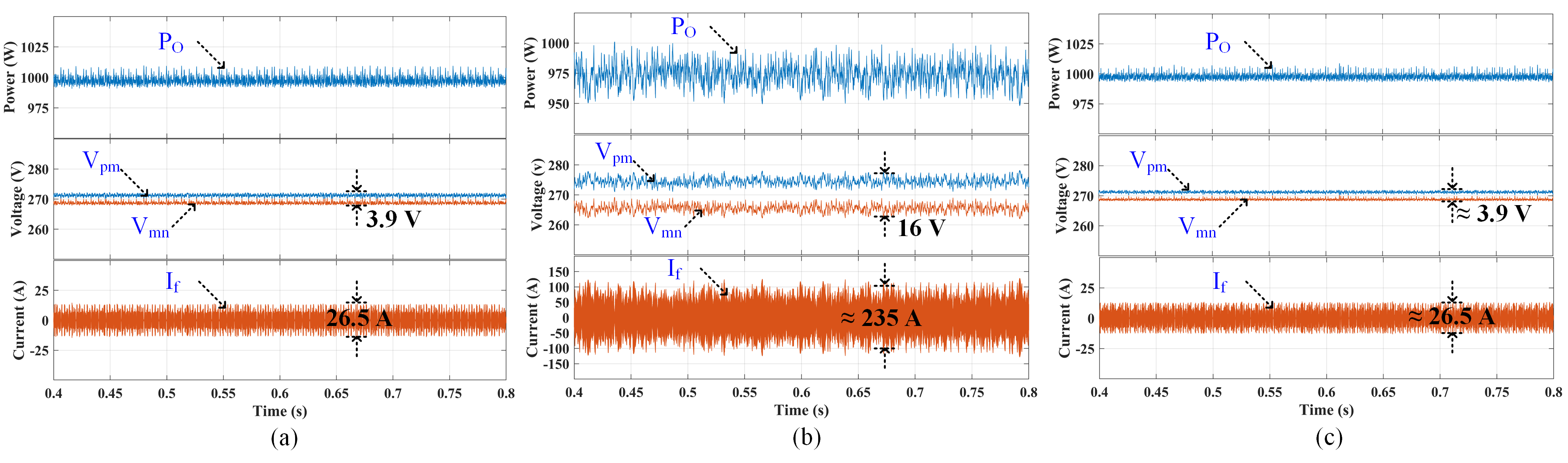}
		\caption{Output waveforms of hybrid Vienna rectifier with SLCC; a) L = 2.2 $\mu$H \& C = 4.7 $\mu$F, b) L = 0.0 $\mu$H \& C = 4.7 $\mu$F, and c) L = 0.0 $\mu$H \& C = 150 $\mu$F.}
		\label{F6}
\end{figure*}
    
\begin{table}[]
\centering
\caption{Hybrid Vienna Rectifier Parameters}
\scalebox{0.9}{%
\begin{tabular}{c|c} 
 \hline
\textbf{Simulation Parameter} &  \textbf{Value} \\
\hline
Input phase voltage ($v_a$) & 115 V \\
Input line frequency ($f_{o}$) & 360-800 Hz \\
Output dc-link voltage ($v_{o}$) & 270 V\\
Output rated current ($I_{o}$) & 3.72 A\\
Switching frequency ($f_{s}$) & 25 kHz \\
Split capacitance ($C_1$, $C_2$) & 220 uF \\ 
SLCC inductance ($L$) & 2.2 uH \\
SLCC capacitance ($C$) & 4.7 uF \\ 
\hline
\end{tabular}}
\end{table}

\section{Simulation Results}
The performance of the proposed hybrid Vienna rectifier is validated using MATLAB/Simulink simulations with the parameters listed in Table I. The converter is designed to process 1 kW from a 115 V, 360-400 Hz three-phase source and generate a regulated 270 V dc output. The Vienna rectifier in the proposed hybrid topology is controlled using hysteresis current control, whereas the SLCC is operated using complementary square-wave gating signals. Specifically, $S_7$ is driven by a 25-kHz square-wave signal, while its complementary signal is applied to $S_8$, enabling alternating charge-transfer operation of the SLCC.

Fig. \ref{F6} compares the balancing performance of the proposed hybrid Vienna rectifier with and without the inductor $L$. The results for the proposed SLCC with $L=2.2~\mu$H and $C=4.7~\mu$F are shown in Fig. \ref{F6}(a). It can be observed that the split dc-link capacitor voltages are effectively balanced, with a maximum voltage deviation of only 3.9 V. At the same time, the inductor limits the transient current during the balancing process, resulting in a peak-to-peak capacitor current of 26.5 A. To highlight the role of the inductor in limiting the balancing current, $L$ is removed from the SLCC, and the corresponding results are shown in Fig. \ref{F6}(b). Although capacitor voltage balancing is still achieved, the voltage deviation increases to 16 V, while the peak-to-peak capacitor current increases significantly to 235 A. Such a large transient current can increase conduction losses and impose excessive current stress on the semiconductor devices and the balancing capacitor.
\begin{figure}[t!]
		\centering
		\includegraphics[width=0.7\linewidth]{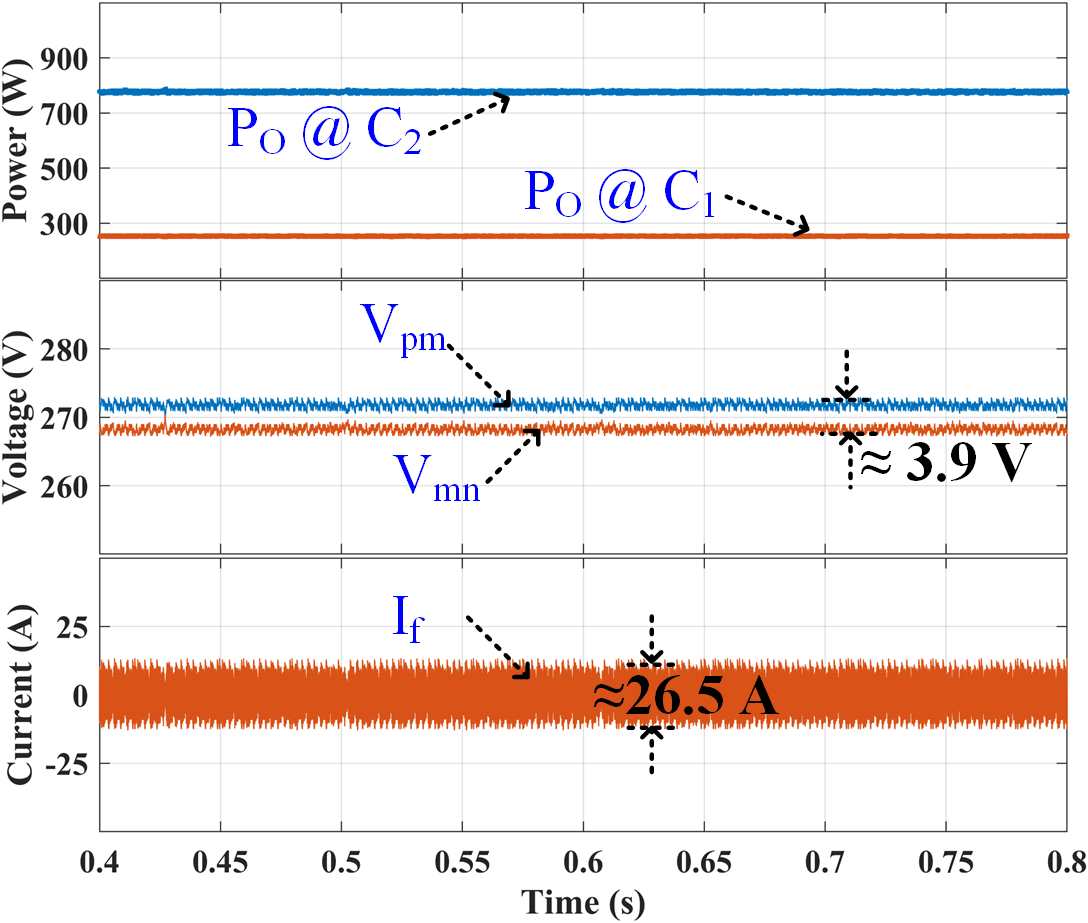}
		\caption{Output waveforms of hybrid Vienna rectifier with SLCC and unequal power distribution between the split dc-link capacitors.}
		\label{F8}
\end{figure}
An alternative approach to reducing the voltage deviation and balancing current is to increase the capacitance of the SLCC. Accordingly, the value of $C$ is increased from 4.7~$\mu$F to 150~$\mu$F while removing the inductor $L$. Under this condition, the voltage deviation is reduced to 3.9 V and the peak-to-peak balancing current decreases to 26.5 A, which are comparable to those obtained with the proposed LC-based SLCC. However, this improvement requires a 31.91-fold increase in capacitance, resulting in a significant increase in the size and weight of the balancing circuit and consequently reducing the converter power density. To further quantify the resulting size and weight trade-off, commercially available components are considered. The proposed SLCC employs a 4.7~$\mu$F, 450-V polypropylene film capacitor (TDK B32674D4475J000, 20 g) and a 2.2~$\mu$H, 28-A inductor (Wurth Elektronik 7443630220, 15.4 g). The combined weight of these components is only 35.4 g. In contrast, the capacitor-only solution requires a 150~$\mu$F, 450-V film capacitor, implemented using two 75~$\mu$F capacitors (TDK B32778G4756J000) connected in parallel, with a combined weight of 180 g. Thus, the proposed LC-based SLCC reduces the component weight of the balancing circuit by 144.6 g, corresponding to an 80.3\% reduction compared with the capacitor-only solution.

\subsection{SLCC with loading on both split capacitors}
The applicability of the proposed SLCC for balancing the split dc-link capacitors under unequal loading conditions is verified for Fig. \ref{F5}(b), and the corresponding results are presented in Fig. \ref{F8}. As shown in the figure, the loads connected across the split capacitors are intentionally made unequal, with 250 W delivered by the upper capacitor $C_1$ and 750 W delivered by the lower capacitor $C_2$. Despite this unequal power distribution, the proposed SLCC maintains the capacitor voltages close to each other, with a maximum voltage deviation of only 3.9 V. The corresponding SLCC current $I_f$ exhibits a peak-to-peak value of 26.5 A during the balancing process. These results demonstrate that the proposed SLCC can effectively maintain the voltage balance of the split dc-link capacitors even under unequal loading conditions.
\begin{figure}[t!]
		\centering
		\includegraphics[width=0.7\linewidth]{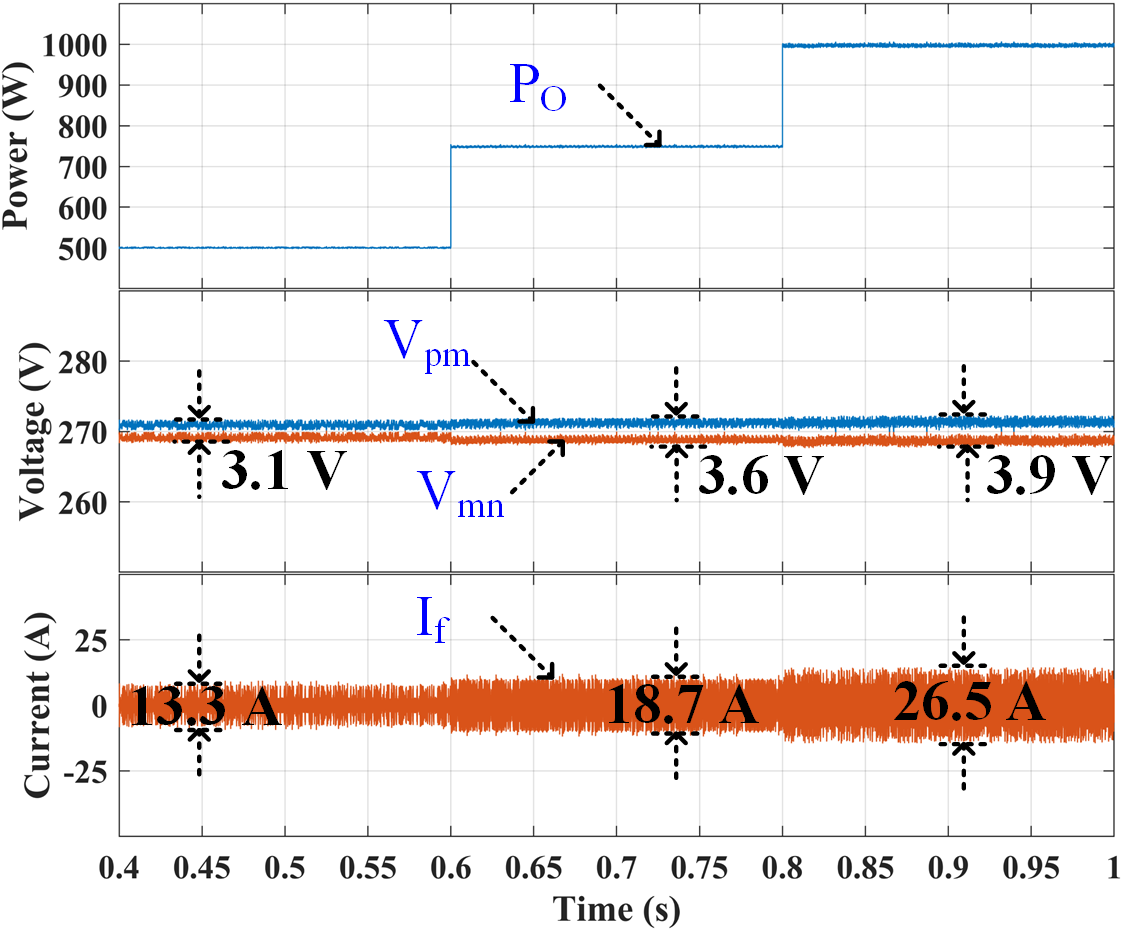}
		\caption{Dynamic response of hybrid Vienna rectifier with SLCC (shown in figure 1) with respect to variation in output power delivered.}
		\label{F7}
\end{figure}
\subsection{Dynamic Response}
The dynamic performance of the proposed converter is evaluated by applying stepwise changes in the output power from 500~W to 750~W and subsequently to 1~kW, as shown in Fig.~\ref{F7}. The output power is increased from 500~W during 0-0.6~s to 750~W during 0.6-0.8~s and finally to 1~kW during 0.8-1.0~s. With these power transitions, the voltage difference between the split capacitors increases only slightly from 3.1~V at 500~W to 3.6~V and 3.9~V at 750~W and 1~kW, respectively. Correspondingly, the peak SLCC current increases from 13.3~A to 18.7~A and 26.5~A as the output power increases. Importantly, no noticeable voltage or current spikes are observed during the transitions, indicating a smooth transient response and effective capacitor-voltage regulation. These results demonstrate that the proposed SLCC can accommodate changes in output power while maintaining a controlled capacitor-voltage imbalance and avoiding excessive transient currents.


\section{Conclusion}
A hybrid Vienna rectifier incorporating a switched inductor-capacitor circuit (SLCC) was proposed for 270 V dc bus applications in more electric aircraft. The proposed SLCC enables dc-link capacitor voltage balancing while simultaneously providing the required voltage step-down operation. By incorporating an inductor into the switched-capacitor balancing path, the transient charging current is significantly reduced compared with a capacitor-only balancing circuit. MATLAB/Simulink results demonstrate that the proposed topology achieves effective dc-link capacitor voltage balancing with substantially lower capacitance. In comparison, the proposed circuit reduces the balancing circuit weight by approximately 80.3\%, thereby offering improved power density and reduced converter size.

As part of future work, a hardware prototype will be developed to experimentally validate the proposed topology and evaluate its efficiency, dynamic response, and other relevant performance indices.


\begin{thebibliography}{00}
\bibitem{ref1} 
P. J. Ansell and K. S. Haran, ``Electrified Airplanes: A Path to Zero-Emission Air Travel," \emph {IEEE Electric. Mag.}, vol. 8, no. 2, pp. 18-26, June 2020.

\bibitem{ref2} 
M. Sinnett, ``787 no-bleed systems: Saving fuel and enhancing operational efficiencies,” \emph {IAero Quart.}, vol. 18, pp. 6–11, Apr. 2007.

\bibitem{ref3} 
J. Chen, J. Shen, J. Chen, P. Shen, Q. Song and C. Gong, ``Investigation on the Selection and Design of Step-Up/Down 18-Pulse ATRUs for More Electric Aircrafts,"  \emph {IEEE Trans. Transport. Electrific.}, vol. 5, no. 3, pp. 795-811, Sept. 2019.

\bibitem{ref4}
A. L. Soares, A. C. O. Neto, V. F. Barbosa, G. B. Lima and L. C. G. Freitas, "Project and Performance Evaluation on an Optimized 18-Pulse Rectifier With Delta-Differential Connection ATRU and Cascaded Boost Converters for More Electric Aircraft," \emph {IEEE Access}, vol. 10, pp. 68397-68415, 2022.

\bibitem{ref5}
H. Saini, N. Sandeep and S. P. P, "A Simplified 24-Pulse Diode Rectifier for More Electric Aircrafts,"  \emph {IEEE Trans. Ind. Appl.}, vol. 61, no. 4, pp. 6736-6746, July-Aug. 2025.

\bibitem{ref6}
R. Abdollahi, A. Salemnia and G. B. Gharehpetian, "A Modified 72-Pulse Rectifier for Harmonic Suppression in More Electric Aircraft Applications," \emph {IEEE Trans. Transport. Electrific.}, vol. 10, no. 2, pp. 3807-3815, June 2024.

\bibitem{ref6a}
F. A. Khera, M. Ahmadi Darmani, F. M. Aboshady and P. Wheeler, "TBB-Based AC/DC Modular Converter Design for High-Power Electrified Aircraft,"\emph {IEEE Trans. Transport. Electrific.},  vol. 11, no. 6, pp. 13963-13975, Dec. 2025.

\bibitem{ref6b}
A. Trentin et al., "Research and Realization of High-Power Medium-Voltage Active Rectifier Concepts for Future Hybrid-Electric Aircraft Generation,"\emph {IEEE Trans. Ind. Electron.},  vol. 68, no. 12, pp. 11684-11695, Dec. 2021.

\bibitem{ref7}
A. Mallik and A. Khaligh, "An Integrated Control Strategy for a Fast Start-Up and Wide Range Input Frequency Operation of a Three-Phase Boost-Type PFC Converter for More Electric Aircraft," in IEEE Transactions on Vehicular Technology, vol. 66, no. 12, pp. 10841-10852, Dec. 2017.

\bibitem{ref8}
S. Gangavarapu and A. K. Rathore, "A Three-Phase Single-Sensor-Based Cuk-Derived PFC Converter With Reduced Number of Components for More Electric Aircraft," in IEEE Transactions on Transportation Electrification, vol. 6, no. 4, pp. 1767-1779, Dec. 2020.

\bibitem{ref9}
S. Gangavarapu and A. K. Rathore, "Analysis and Design of Interleaved DCM Buck–Boost Derived Three-Phase PFC Converter for MEA," in IEEE Transactions on Transportation Electrification, vol. 7, no. 3, pp. 1954-1963, Sept. 2021.

\bibitem{ref10}
X. Liu, P. Bao, K. Lei, Y. Feng and X. Zhang, "Vienna-Based Hybrid Three-Phase Step-Down PFC Rectifier for More Electric Aircraft," in IEEE Transactions on Transportation Electrification, vol. 11, no. 1, pp. 2181-2192, Feb. 2025.

\bibitem{ref11}
Q. Chang, B. Zhou, C. Lu and J. Wei, "Improved Three-Level Third-Harmonic Current Injection Active Filter Circuit for the Three-Phase Diode Rectifier in Aircraft," in IEEE Transactions on Industrial Electronics, vol. 72, no. 7, pp. 6604-6614, July 2025.

\end{thebibliography}
\end{document}